\documentclass[prd,tightenlines,nofootinbib,superscriptaddress,twocolumn]{revtex4}
\usepackage[colorlinks=true,linkcolor=blue,citecolor=magenta,linktocpage=true]{hyperref}

\usepackage{mathtools}
\usepackage{amssymb}
\usepackage{dsfont}
\usepackage{lipsum}
\usepackage{mathtools}
\usepackage{tcolorbox}

\usepackage[makeroom]{cancel}

\def\be{\begin{equation}}
\def\ee{\end{equation}}
\def\beq{\begin{eqnarray}}
\def\eeq{\end{eqnarray}}
\def\dd{{\rm d}}

\begin{document}

\title{Can the late time cosmic acceleration be interpreted as a Steady State attractor?}

\author{{\bf Jean-Philippe Uzan}}\email{uzan@iap.fr}
\affiliation{Institut d'Astrophysique de Paris, UMR-7095 du CNRS, Paris, France,}
\affiliation{Center for Gravitational Physics and Quantum Information,
Yukawa Institute for Theoretical Physics, Kyoto University, 606-8502 Kyoto, Japan.}

\date{\today}
\begin{abstract}
It is a striking fact that the late time cosmic acceleration has a dynamics similar to the Steady state model once the cosmological constant is interpreted as a constant energy density. Indeed, one would require matter creation  in order to counterbalance cosmic matter dilution, a physical phenomena structurally forbidden in the standard {\em Big Bang model}, relying on General Relativity,  thanks to the Bianchi identities. It is however well-established that non-conservation of the total stress-energy tensor can be incorporated consistently by shifting to trace-free, or unimodular, gravity. Interestingly,  in the cosmological context, the source term remains free and one can demonstrate that any background expansion history $H(a)$ can be reconstructed by a proper choice which, in particular, allows for mimicking dark energy models. This is encouraging to study to which extent such a reading of the cosmic acceleration as a late time Steady state phase can be made. It would have the benefit, inherited from trace-free gravity, that vacuum energy does not gravitate, hence avoiding the cosmological constant problem that still plagues any dark energy phenomenological model. This class of models contains the $\Lambda$CDM as a limit and offer a new physical interpretation of the cosmological constant  as the asymptotic constant matter density determined by the matter creation rate. Several physical phenomena can be responsible for the matter creation, the rate of which is actually so small that it remains undetectable in laboratory experiments and astrophysics. But, as we shall show, the existence of an integrability condition constrains the source term at the perturbation level: matter creation if responsible for the late time acceleration is expected to have a major impact on the matter power spectrum. In the simplest case of a source term proportional to the density, we conclude that the large scale structure constrains particle creation to be smaller than one proton per kilometer cube per million years, hence a million time smaller than what would be required to ensure a late time steady state phase. It follows that the large scale structure do set stronger constraints on particle creation than the background dynamics. In particular, a weaker creation rate may offer a mechanism  to alleviate the $S_8$ tensions with leaving no impact on the background dynamics.
\end{abstract}
\maketitle

\section{The tales of two cosmological models, the cosmological constant and matter creation}

The standard cosmological model relies on general relativity as a good description of gravity and the validity of the Copernican principle. It gives an excellent phenomenological description of our universe at the expense of introducing dark matter and a cosmological constant, the latter being often replaced by dark-energy model or, for many data analysis, by {\em ad-hoc} parameterization of its equation of state. Indeed, none of these models solved the problem of the vacuum energy~\cite{Wei89}.

{\em Precision cosmology} thanks to exquisite astrophysical data faces tensions that are usually interpreted as a sign for new physics. Indeed, while we may well be able to demonstrate that some of the hypothesis of the $\Lambda$CDM model do not hold, we may be limited in determining the ``true'' nature of this new physics. It has long be known that since most of our data are localized on our past lightcone, observations do face degeneracies in their interpretation~\cite{ellisetalobs,Uzan:2008qp,Dunsby:2010ts} making hypothesis such as the Copernican principle, key ingredients on the whole interpretation scheme and for the existence of new physical degrees of freedom. Even, under this assumption, many expansion histories -- including the large scale structure -- can be reconstructed with different theories, both within general relativity~\cite{Uzan:2006mf} or other theories of gravity~\cite{Boisseau:2000pr}. The profusion of dark-energy models have led to think on the best parameterization of the dark energy equation of state~\cite{Chevallier:2000qy,Linder:2002et} and on the necessity to test the hypothesis of the cosmological model~\cite{Uzan:2006mf,Uzan:2009mx,Uzan:2010ri}.

This article proposes to revisit an old idea that has been competing with the Big-Bang model for decades in order to give a different lecture of the $\Lambda$CDM, indeed that would also require new physics but of a different nature than dark energy and above all by changing the way we interpret the late time acceleration of the universe and thus the cosmological constant. This {\em exercice de style} is an example of the theoretical degeneracies that we may have to face even with perfect data. As detailed in Ref.~\cite{ORaifeartaigh:2015edz}, Einstein attempted as early as 1931 to design a model of the universe in which the expansion rate remains essentially unchanged due to a continuous generation of matter from empty space. The idea was then further developed to give rise to the {\em Steady state model}~\cite{Bondi:1948qk,Bondi:1954qj,SSmodel1} with the main goal to avoid the initial singularity. Indeed, from the conservation equation
\be\label{e.conseq0}
\dot \rho + 3H(\rho + P) = Q(\rho) = \Gamma \rho
\ee
one estimates that the matter production needed to compensate the cosmic dilution shall be of the order  $3H_0\rho_{c0}\sim9H_0^3/8\pi G$  for $\rho$ to remain constant. This corresponds to  about  1 proton per km$^{3}$ and yr$\sim $1 per m$^{3}$ and Gyr, {\em i.e.} one Solar mass per Mpc$^3$ and year, hence too tiny to be observable in the laboratory or on any astrophysical scales

While incompatible with most of the cosmological observations,  including radio sources~\cite{Ryle:1961},  X-ray background~\cite{Gould:1963yy}, the cosmic microwave background~\cite{Weinberg:1972kfs,Wright:1994ah} and big bang nucleosynthesis~\cite{Pitrou:2018cgg}; see Ref.~\cite{Kragh:1996,Kragh:2012hb} for a historical discussion, it has the appealing feature that matter creation makes matter behave as a cosmological constant. Assuming $3H^2=\kappa\rho$, the matter conservation equation~(\ref{e.conseq0}) rewrites as
\be\label{e.conseqlna}
\frac{\dd \ln\rho}{\dd \ln a} +3(1+w) = \frac{\Gamma}{\sqrt{\kappa\rho/3}}
\ee
leading to
\be\label{e.rhodea-SS}
 \rho = \left( \sqrt{\rho_{m0}} a^{-3(1+w)/2} + \sqrt{\rho_\Lambda} \right)^2
\ee
once one makes the identifications
\be
\sqrt{\frac{\kappa \rho_\Lambda}{3}}\equiv \frac{\Gamma}{3(1+w)}
\quad\hbox{and}\quad
\sqrt{\rho_{m0}}\equiv\sqrt{\rho_0}-\sqrt{\rho_\Lambda}\,
\ee
with $\rho_0\equiv\rho(a=a_0)$ -- we assume $a_0=1$ all along -- the integration constant of Eq.~(\ref{e.conseqlna}). In such a vision, the universe contains a single component that enjoys as limiting behaviors,  a matter component when $a\ll1$, ``matter'' being defined  by analogy  through the scaling $a^{-3}$ and a ``cosmological constant ''when $a\gg1$ -- setting $w=0$ here. Indeed the Friedman equation will contain an extra-component scaling as $a^{-3/2}$ that will affect the late time dynamics and could be interpreted as dark energy since it would correspond to an equation of state $w=-1/2<-1/3$ in the standard interpretation. This picture  is physically different from the interaction with a ``dark'' component as {\em e.g.}, in scalar-tensor theories, in which the total stress-energy tensor remains conserved. Nevertheless, in both cases, the relation between the equation of state and the redshifting is modified since a pressureless component ($w=0$) does not scale as $a^{-3}$, a point that require care when one interprets sata.   \\

While inspiring, this insight is actually flawed  from the start since {\em matter creation is not compatible with general relativity}  because the Bianchi identities imply the conservation of the total stress-energy tensor $\nabla_\mu T^{\mu\nu}=0$. Indeed, a single component can interact with a dark component so that its conservation equation is modified while the total stress-energy tensor is conserved~\cite{Pitrou:2023swx,Uzan:2023dsk}. In the present exampleof Eqs.~(\ref{e.conseq0}-\ref{e.rhodea-SS}) one shall have $\ddot a/a=-\kappa(\rho+3P)/6+\Gamma\kappa\rho/6H$ which cannot derive from the Einstein equations.

This was actually acknowledged by Hoyle~\cite{SSmodel1} who proposed to modify the Einstein equations as $G_{\mu\nu}+ \nabla_\mu C_\nu = \kappa T_{\mu\nu}$ with $C^\mu = (\Gamma/\kappa) u^\mu$ a timelike vector field. Hence, from the Bianchi identities, $\nabla_\mu T^{\mu\nu}=\nabla_\mu \nabla^\mu C^\nu$. Indeed, in  a Friedman-Lema\^{\i}tre spacetime, one gets the standard $00$ field equation $H^2=\kappa\rho/3$ together with $Q=\Gamma\rho$ for the conservation equation~(\ref{e.conseq0}). This led many later studies to assume that the $(00)$-Einstein equation remains unchanged while the conservation equation is modified, which in return implies for consistency a change of the $ii$-Einstein equation. Besides, this model {\em does not resolve the cosmological constant problem} so is no better than any dark energy model. Indeed the conservation equation~(\ref{e.conseq0}) opens the possibility to reconstruct a more general source terms $Q(\rho)$ reproducing a given equation of state $w(a)$, which may explain the interest of matter creation in connection with the dark sector~\cite{Lima:1999rt,Zimdahl:1999tn,Steigman:2008bc,Lima:2009ic,Carneiro:2014fea,Nunes:2016aup,Lima:2025yza,Cardenas:2025sqf} and even as a competitor to resolve the Hubble tension~\cite{Perez:2020cwa,Schiavone:2026agq}.\\

In order to formulate a consistent theory that can incorporate matter creation while resolving the cosmological constant, the simplest to consider the trace-free formulation of Einstein equation~\cite{Ellis:2010uc,Ellis:2013uxa}. This actually old proposal, essentially initiated by Einstein~\cite{Ein19}  and revived in the context of the cosmological constant problem~\cite{Wei89} and more recently reformulated as {\em unimodular gravity}~\cite{AndFin71,Buchmuller:1988wx,Unr89,FinGalBau00,Smo09} basically amounts to consider the cosmological constant as a Lagrange multiplier for the volume in the Einstein-Hilbert action. As a consequence, it has two advantages:   (1)  since it gets rid of any trace part of the matter stress-energy tensor, vacuum energy does not gravitate and (2) the Bianchi identities still satisfied by the Einstein tensor {\em does not} imply the conservation of the total stress-energy tensor; see also Ref.~\cite{Bengochea:2023dep} for a discussion on standard isconceptions in unimodular gravity. When imposed, they translate to a constraint and the cosmological constant reduces to a pure integration constant so that one recovers standard general relativity. Hence, this formulation remains very close to general relativity since in particular the vacuum solutions of both formulations are identical, hence all results from the Schwarzschild and Kerr black hole solutions remain valid and so do most tests of general relativity. This motivated to investigate to which extent it is distinguishable from General Relativity~\cite{Carballo-Rubio:2022ofy,Alvarez:2005iy}. Interestingly, when analyzed as a constrained Hamiltonian system~\cite{Unr89,Henneaux:1989zc} , the  theory enjoys  a global mode associated to the determinant of the metric that can be interpreted as a “cosmic time” canonically conjugate to the cosmological constant so that it may evade the problem of time -- see however Ref.~\cite{Kuchar:1991xd}.

While matter creation within trace-free gravity has already been considered~\cite{Calogero:2011re,Josset:2016vrq,Garcia-Aspeitia:2019yni,Cruz:2024inn,Cardenas:2026dtv}, this text proposes, first to give in \S~\ref{sec2} a general description of the construction of a cosmological model including the cosmological perturbation theory. Then, Section~\ref{sec3} gives a general method to solve the background equations once a source term is specified. The application to the simplest $Q=\Gamma\rho$ shows that one can interpret the late time cosmic acceleration era as a Steady state phase -- which is actually the case even if $Q=0$ in trace-free gravity~\cite{Ellis:2013uxa}. Then it considers the reconstruction problem in order to demonstrate that any expansion history $H(a)$ can be recovered by a proper choice of $Q(\rho)$ with an application to the CPL equation of state. To finish, we take into account the growth of the large scale structure to show that the integrability constraint has a consequences on the perturbation the amplitude of which can be estimated analytically to conclude that in the simplest model $Q=\Gamma\rho$, $\Gamma$ has to be at least one million time smaller than the value required to explain the accelerated expansion. Indeed, such a small amount of matter creation will not affect the background dynamics while allowing one to suppress density contrast on small scale, hence a candidate to resolve the $S_8$ tension. Section~\ref{sec4} discusses the advantages of such a description and the consequences that its possibility implies on the degeneracies of interpretations of the same data.

\section{Consistent cosmological models with matter creation}\label{sec2}

\subsection{Generalities}

Given the introductory discussion,  we  consider the trace-free Einstein tensor
\be
\hat{G}_{\mu\nu} := R_{\mu\nu} - \frac{1}{4}\,R g_{\mu\nu} \ ,
\ee 
hence $\hat{G}^\mu_\mu = 0$ and the similar expression $\hat T_{\mu\nu}$ for the stress-energy tensor and adopt the trace-free Einstein equations 
\begin{equation} \label{e.FTeq}
\hat{G}_{\mu\nu} = \kappa \hat{T}_{\mu\nu}\,
\end{equation}
as  the gravitational field equations instead of the usual Einstein equations. While the geometric Bianchi identities ($\nabla_\mu G^{\mu\nu}=0$) still holds, it does not imply $\nabla_\mu T^{\mu\nu}=0$ but, as explained in Ref.~\cite{Wei89}, the theory has a new {\em integrability condition}. Indeed, assume that
\be\label{e.ETcons}
\nabla_\mu T^{\mu\nu} = Q^\nu,
\ee
then using that $\nabla_\mu\hat G^{\mu\nu}=g^{\mu\nu}\nabla_\mu R/4$ and  $\nabla_\mu\hat T^{\mu\nu}=Q^\nu-g^{\mu\nu}\nabla_\mu T/4$,  the field equations~(\ref{e.FTeq}) lead to the constraint
\be\label{e.TFintegrability}
4 U = R +\kappa  T \,,\qquad
\nabla_{\mu} U=  \kappa Q_\mu\ .
\ee
Note that the latter implies $\epsilon^{\mu\nu\rho\sigma}\nabla_\nu\nabla_\mu U=0$, {\em i.e.} that $\partial_{[\nu}Q_{\mu]}=0$. On the one hand, in the absence of particle creation, $Q^\mu=0$, so that the constraint simplifies to  $R+\kappa T\equiv 4\hat\Lambda=4\kappa\rho_\infty$, $\hat\Lambda$ being an integration constant that is {\em dynamically} equivalent to but {\em physically} different from a cosmological constant and in particular, interpretable as a constant matter density $\rho_\infty$. On the other hand, it provides a full set of consistent equations in the case of particle production, whatever the functional form and physical origin of $Q^\mu$.\\

To go further, we introduce a unit timelike vector field $u^\mu$ -- {\em i.e.} $u_\mu u^\mu=-1$ that allows us to perform a  $1+3$ splitting ~\cite{Ellis:1998ct}  of the field equations.  Decomposing its gradient as
\be
\nabla_\mu u_\nu = \frac{1}{3}\theta h_{\mu\nu} - u_\mu a_\nu + \sigma_{\mu\nu}+\omega_{\mu\nu}\,,
\ee
with $h_{\mu\nu}=g_{\mu\nu}+u_\mu u_\nu$ the projection tensor, the Raychaudhuri equation ($\dot\theta=u^\mu\nabla_\mu \theta$) takes the form
\be\label{e.fried13a}
\dot\theta+\frac{1}{3}\theta^2 = a^\mu a_\mu +2(\omega^2-\sigma^2) + h^\nu_\mu\partial_\nu a^\mu - R_{\mu\nu} u^\mu u^\nu\,
\ee
where the acceleration is defined as $a^\mu=u^\alpha\nabla_\alpha u^\mu$. When the vorticity vanishes ($\omega=0$), the hypersurfaces that are locally perpendicular to the flow $u^\mu$  can be globally extended and $h_{\mu\nu}$ is identified as their induced metric so that their extrinsic curvature is $K_{\mu\nu}=\frac{1}{3}\theta h_{\mu\nu} + \sigma_{\mu\nu}$. Hence, the Gauss equation ${}^{(3)}R +K^2 - K_{\alpha\beta}K^{\alpha\beta}= 2G_{\mu\nu} u^\mu u^\nu$ reduces to
\be\label{e.fried13b}
{}^{(3)}R =-\frac{2}{3}\theta^2+2\sigma^2 + 2G_{\mu\nu}u^\mu u^\nu\,.
\ee
To finish if we decompose the source term according to
\be\label{e.Qdec}
Q^\mu = Q u^\mu+f^\mu\,,
\ee
with $f^\mu u_\mu=0$, the projection of the conservation equation~(\ref{e.ETcons}) along $u^\mu$ gives
\be\label{e.cons1+3}
\dot\rho +3\theta (\rho + P) = Q\,,\qquad
\bar\nabla_\mu P +(\rho+P) a_\mu = f_\mu
\ee
assuming a fluid with stress-energy tensor $T_{\mu\nu}=\rho u_\mu u_\nu + P h_{\mu\nu}$ and using the definitions $\dot X=u^\alpha\nabla_\alpha X$ and $\bar\nabla_\mu X^\alpha_\beta= h_\mu^\nu h^\alpha_\rho h^\beta_\sigma \nabla_\nu X^\rho_\sigma$. Equations~(\ref{e.fried13a}-\ref{e.fried13b}) and~(\ref{e.cons1+3}) are fully general and do not assume the Einstein equations nor the Copernican principle.

\subsection{Background cosmology}

We specify these equations to the case of a Friedman-Lema\^{\i}tre spacetime with metric 
\be
\dd s^2=-\dd t^2 +a^2(t)\gamma_{ij}\dd x^i \dd x^j
\ee
so that $\sigma=0$, ${}^{(3)}R =-6K/a^2$ and $\theta=3H\equiv 3\dot a/a$ -- which implies that $\dot\theta + \theta^2/3=3\ddot a/a$ once $u^\mu$ is chosen as he tangent vector to the worldlines of comoving observers, {\em i.e.} $u^\mu=\delta^\mu_0$. Then, Eqs.~(\ref{e.fried13a}-\ref{e.fried13b}) reduce to
\be\label{e.feq1}
\frac{\ddot a}{a}=-\frac{1}{3}R_{\mu\nu}u^\mu u^\nu\,, \qquad
H^2 + \frac{K}{a^2} = \frac{1}{3}G_{\mu\nu}u^\mu u^\nu
\ee
independently of whether the Einstein equations hold or not.  When they do, the r.h.s. are $R_{\mu\nu}u^\mu u^\nu=\kappa(\rho+3P)$ and $G_{\mu\nu}u^\mu u^\nu = \kappa \rho$ so that we recover the standard Friedman equations from which we obtain the matter conservation by deriving the second and replacing $\ddot a /a$ thanks to the first.

Now, in the case of trace-free gravity, the trace-free stress-energy tensor for a fluid is
\be
\hat T_{\mu\nu} = \hat G_{\mu\nu} =(\rho+P)\left(u_\mu u_\nu +\frac{1}{4} g_{\mu\nu}\right)\,
\ee
so that all expressions will only include the combination $(\rho+P)$, hence the reason for the vacuum energy not to gravitate. Then, since $R_{\mu\nu}u^\mu u^\nu=\hat G_{\mu\nu}u^\mu u^\nu  -R/4$ and $G_{\mu\nu}u^\mu u^\nu =\hat G_{\mu\nu}u^\mu u^\nu  +R/4$, it is easy to check that the two equations~(\ref{e.feq1}) are identical once the expression of the Ricci scalar $R=6(H^2+\ddot a/a +K/a^2)$ is used. We are thus left with a unique Friedman equation
\be\label{e.FLTF0}
H^2-\frac{\ddot a}{a} + \frac{K}{a^2} =\frac{\kappa}{2}(\rho+P)\,.
\ee
Then, the conservation equation~(\ref{e.TFintegrability}) simplifies to $\dot U=-\kappa Q$. Expressing the Ricci scalar in the integrability constraint $4U=R+T$ and combining with Eq.~(\ref{e.FLTF0}) shows that the cosmological dynamics of trace-free models with matter creation (Q-TF) is dictated by
\beq
&& 3\left(H^2+ \frac{K}{a^2}\right) = \kappa \rho + U \label{e.FLTFQ1}\\
&&\dot \rho + 3H(\rho + P)\ = Q \,,\label{e.FLTFQ2}\\
&& \dot U = - \kappa Q \,, \label{e.FLTFQ3} 
\eeq
which imply that whatever $Q$
\be \label{e.FLTFQ4}
\dot H -\frac{K}{a^2} = -\frac{1}{2}(\rho+P)\,
\ee
and
\be\label{e.rhotot}
(\kappa\rho + U)^. =-3H\kappa\rho(1+w)\,.
\ee
Again, when $Q^\mu=0$, $U=\Lambda$ and one recovers the standard Friedman equations.

\subsection{Perturbation theory}

We follow Ref.~\cite{Peter:2013avv} to sketch the description of perturbations in trace-free gravity. In the standard perturbation theory, the perturbed Einstein equations $\delta G^\mu_\nu=\kappa \delta T^\mu_\nu$ provide 4 independent equations for the scalar modes. Indeed in trace-free gravity $\delta \hat G^\mu_\nu=\kappa \delta \hat T^\mu_\nu$ provides only 3 independent equations that have to be supplemented with the integrability condition. Starting with scalar modes after the matter-radiation equality with a spacetime metric assumed to be
\be
\dd s^2 = -a^2[(1+2\phi)\dd \eta^2 +(1-2\psi)\delta_{ij}\dd x^i\dd x^j]
\ee
at linear order. Using the expressions
\beq
2a^2\delta\hat G^0_0 & =&  -\Delta(\phi+2\psi) -3\left[ \psi''+ {\cal H}((\phi'-\psi') \right. \nonumber\\
&& \qquad\qquad\qquad\quad \left.+2({\cal H}'-{\cal H}^2)\phi \right]  \,, \\
a^2\delta\hat G^0_i & =& -2\partial_i(\psi'+{\cal H}\phi) \,,\\
a^2\delta\hat G^i_j & =& \frac{1}{2}\left[ \psi''+ {\cal H} (\phi'-\psi') +2({\cal H}'-{\cal H}^2)\phi +\Delta\phi\right]\delta^i_j  \nonumber \\
&& -\partial^i\partial_j (\phi-\psi)\,,
\eeq
and 
\beq
\delta\hat T^0_0 &=& -\frac{3}{4}(1+c_s^2)\delta \rho \,,\\
\delta\hat T^0_i  &=& (1+w)\rho v_i \,,\\
\delta\hat T^i_j  &=&  \frac{1}{4}(1+c_s^2)\delta \rho\,,
\eeq
we obtain the three independent Einstein equations
\beq
&&\phi-\psi =0\,, \label{e.EFE1}\\
&&\psi'+{\cal H}\phi=-\frac{\kappa}{2}\rho a^2(1+w)v  \label{e.EFE2}
\eeq
with the usual notation ${\cal H}=a'/a$ and $u^\mu=(1-\phi,v^i)/a$ with $v_i=\partial_i v$ for the scalar mode and we assume that the fluid has no anisotropic stress. Since they derive respectively  from the spatial traceless and the $0i$ parts, these two equations are indeed similar as in general relativity.  Then, we rewrite $\delta\hat G^0_0=\delta\hat T^0_0$ as $\delta G^0_0= \kappa \delta T^0_0 -\delta U$ and use Eq.~(\ref{e.EFE1}) to get
\be\label{e.EFE3}
\Delta\phi = \frac{\kappa a^2}{2}\left[\delta\rho -3{\cal H}\rho(1+w)v\right]  +\frac{a^2}{2}\delta U\,.
\ee
The conservation and Euler equations~\cite{Peter:2013avv} are 
\beq
&&\delta\rho'+ \rho(1+w)\left(\Delta v-3\psi'\right) =-3\mathcal H(1+c_s^2)\,\delta\rho \nonumber\\
&&\qquad\qquad\qquad\qquad + a \left[ Q \phi +  Q_{,\rho} \delta\rho\right]  \label{e.continuity} \\ 
&&v'+{\cal H} v  +\phi = -\frac{c_s^2}{\rho(1+w)}\left[\delta\rho - 3{\cal H}\rho(1+w) v \right] \nonumber \\
&&\qquad\qquad\qquad\qquad + \frac{1}{\rho(1+w)}(f- c_s^2aQ v)\label{e.euler}
\eeq
where we have decomposed the source term defined in~(\ref{e.Qdec}) as $Q_\mu= (-aQ(1+\phi), aQv_i +a \bar f_i)$ and set $a \bar f_i=f_i=\partial_i f$. Then, we have to express the integrability condition~(\ref{e.TFintegrability}) as
\be
\delta R - (1-3c_s^2)\kappa\delta\rho =  4\delta U
\ee
with $a^2\delta R =2\Delta(2\psi-\phi)-6\psi'' -6{\cal H}(\phi'+3\psi') - 12({\cal H}'+{\cal H}^2)\phi$ and the projection of $\nabla_\mu U$ along and perpendicularly to $u_\mu$ gives
\beq
&&\delta U' =- a \kappa(Q\phi + Q_{\rho}\delta\rho)\,,\label{e.cc1} \\
&&\delta U = \kappa(a Q v + f ).\label{e.cc2}
\eeq
These two equations need to be consistent which implies that $(a Q v + f )'=  -a (Q\phi + \rho Q_{\rho}\delta)$, which after using that $(aQ)'= a({\cal H}Q+Q_{\rho}\rho')$ gives $Q(v'+ {\cal H}v + \phi)=-\left[Q_{,\rho} \Delta+\frac{f}{a}\right]$, with the definition of the comoving density contrast
\be\label{e.defD}
\Delta\equiv \delta\rho + \rho' v = \delta\rho -3{\cal H}\rho(1+w)v + aQv\,, 
\ee
which, thanks to the Euler equation~(\ref{e.euler}) ,gives the constraint
\be\label{e.cc3}
a\left[Q_{,\rho}-\frac{c_s^2Q}{\bar\rho+\bar P}\right](\delta \rho +\rho' v)+f'+\frac{a Q}{\rho+ P} f=0\,.
\ee

In order to compare with the standard perturbation theory, we need to rewrite this system for the 5 degrees of freedom $(\Delta,v,\phi,\psi)$ and either $\delta U$ or $f$, for which we have 5 independent equations: the field equation~(\ref{e.EFE1}), the field equation~(\ref{e.EFE3}) in which $\delta U$ has been replaced by its expression~(\ref{e.cc2}) so that we recognize~(\ref{e.defD}) on the r.h.s., the Euler equation~(\ref{e.euler}) rewritten in term of $\Delta$, the continuity equation\footnote{One shall express $\psi'$ with Eq.~(\ref{e.EFE2}) and  $\delta\rho$ in term of $\Delta$ and then express $v'$ with the Euler equation, which requires to use  $\rho''=-3{\cal H}'(\rho+ P)-3{\cal H}(1+c_s^2)\rho'+a{\cal H} Q+aQ_{,\rho}\rho'$.}~(\ref{e.continuity}) and the constraint~(\ref{e.cc3});
\beq
&&\phi-\psi = 0 \label{e.pertfin1} \,\\
&&\Delta \phi =\frac{\kappa a^2}{2}\left[ \Delta + f\right] \label{e.pertfin2}\\
&& v'+ {\cal H}v+\phi=\frac{1}{\rho+P} \left(f-c_s^2\,\Delta \right)\,, \label{e.pertfin3} \\
&& \Delta'+(3 {\cal H}-a \Upsilon)\,\Delta+(3{\cal H}-\Xi) f=-(\rho+ P)\Delta v \,, \label{e.pertfin4} \\
&& f'+\Xi f=-a\Upsilon \Delta \,, \label{e.pertfin5}
\eeq
with the definitions
\be
\Xi \equiv\frac{a Q}{\rho+P}\,,
\qquad 
\Upsilon \equiv Q_{,\rho}-\frac{c_s^2Q}{\rho+P} \,.
\ee
Note  that in terms of $\Delta_T\equiv\Delta +f$ Eqs.~(\ref{e.pertfin3}) and~(\ref{e.pertfin5}) combine to give
\be
\Delta_T'+3 {\cal H}\Delta_T=-(\rho+ P)\Delta v\,,
\ee
and~(\ref{e.pertfin2}) shows that $\Delta_T$ is the actual source of the gravitational potential in the Poisson equation, $\Delta \phi =\kappa a^2\Delta_T/2$.

To be complete, we shall mention that the equation for the tensor modes remain unchanged since it derives from the traceless and transverse part of the field equations, hence identical as in general relativity. Similarly the field equation for the vector modes are also identical,
\be
\bar\Phi_i' +{2\cal H}\bar\Phi_i=0\,\qquad
\Delta\bar\Phi_i =- 2\kappa(\rho+P) a^2\bar V_i\,.
\ee
Still, the Euler equation gets a source term
\be
\left[(\rho+P)\bar V_i\right]'+4{\cal H}(\rho+P)\bar V_i=a Q \bar V_i+\bar f_i =0
\ee
since the integrability relation implies $\bar f_i = -a Q \bar V_i$. Hence, $\bar\Phi_i\propto a^{-2}$ and $(\rho+P)\bar V_i\propto a^{-4}$ so that we can discard the vector modes. The tensor equations are indetical as in General Relativity.\\

In conclusion, we have a full set of perturbation equations for the scalar modes in which $f$, or equivalently $\delta U$ is a true degree of freedom.

\subsection{Discussion}

These derivations call for some comments. At the background level, the integrability condition is trivial, which could let think that any function $Q(\rho)$ could be chosen. The perturbation equations however show that there shall exist a consistency condition between $Q$, $Q_{,\rho}$ and $f$ so that in general a particle creation source term is accompanied by a force.

As we have already mentioned, {\em $Q_\mu=0$} allows one to recover general relativity + cosmological constant~\cite{Ellis:2010uc}, and hence the standard $\Lambda$CDM model.

Now, consider the situation in which {\em only $Q=0$}. At the background level, $U$ is constant and one recovers the standard $\Lambda$CDM model expansion history. But, at the perturbation level, Eq.~(\ref{e.pertfin5}) implies that $f'=0$, hence $f({\bf x})$, since $\Xi$ and $\Upsilon$ vanish. Indeed the integrability condition~(\ref{e.TFintegrability}) reads $u^\mu\partial_\mu U=0$, {\em i.e.}, $U$ is constant along each fluid worldline but with $h^\mu_\nu\nabla_\mu U = f_\nu\not=0$. In that sense a mode $\delta U=\kappa f\not=0$ could survive if set to be non-vanishing in the initial conditions. This means that at the perturbation level, one can interpret $f$ as a space dependent cosmological constant. This is clearly not an isocurvature mode in the standard definition since it enters the Poisson equation. Still, since $f$ is constant, $f/ \rho\sim a^{3(1+w)}$ and this mode is negligible in the early universe and plays a role only at late time. The quantity~\cite{Wands:2000dp} $\zeta \equiv \psi + {\cal H}{\delta\rho_T}/{\rho_T}$ with $\kappa\rho_T=\kappa\rho + U$ and $\kappa P_T=\kappa P - U$ is conserved on super-Hubble scales for adiabatic modes. Now, one gets that 
$$
\zeta' \simeq-\frac{{\cal H}(1+c_s^2) f}{\rho+P}
$$
so that we can identify $f$ has a non-adiabatic pressure component $\delta P_{\rm nad}  =-(1+c_s^2)f$. This opens a different phenomenology in which (1) the background dynamics is identical as in the $\Lambda$CDM model and (2) a constant but spatially-dependent mode can become non-negligible at late time, acting as a non-adiabatic component. Indeed, the physical nature of this new degree of freedom is somehow surprising since it sources pure momentum transfer without energy transfer with the standard matter.

Imposing $f=0$ requires from~(\ref{e.cc3}) that $\Upsilon \Delta = 0$ at all time. Indeed this can be achieved by source terms such that $\Upsilon=0$, which leas to $Q(\rho)\propto \rho^{c_s^2/(1+w)}$, a condition that is not satisfied by the simplest $Q=\Gamma\rho$ for pressureless matter.  

In general, once $Q(\rho)$ is fixed by the microphysics, then $f$ is fully determines. Again, this is a structural constraint that derives from the fact that the rotational of $\nabla_\mu U$ vanishes by construction. Hence, at the perturbation level, one does not have the free choice to set $f=0$ and modify only the continuity equation. But, as we have seen, we have a complete set of 2 field equations, 2 conservation equations  and 1 integrability condition for the 5 variables $\phi,\psi,\delta,v,\delta U$ or equivalently $f$. Hence, it completely describes the scalar sector and opens a new phenomenology in particular by constructing models that enjoy the same background evolution, but not at the perturbation level.

\section{Dynamics of Q-TF models}\label{sec3}

So far we have not specified the free source term $Q(\rho)$. We consider two complementary ways to analyze the cosmological dynamics, either by specifying $Q(\rho)$ or by reconstructing it from the cosmological dynamics. Given the current constraints on the standard $\Lambda$CDM, we assume Euclidean spatial section, {\em i.e.}, $K=0$ and consider an equation of state $w=P/\rho$ that is constant for the matter fluid dominating at late time, with $w=0$ in mind for the concrete applications.

\subsection{Direct approach}

First, let us start by stressing that the cosmological dynamics can be integrated, at least parametrically by choosing $\rho$ as a variable.

\subsubsection{Rewriting of the background equations}

Using $\dot U=(\dd U/\dd\rho)\dot\rho$ and  Eq.~(\ref{e.FLTFQ2}) to express $\dot\rho$ as $Q-3H(1+w)\rho$ in which $H$ is then expressed thanks to Eq.~(\ref{e.FLTFQ1}), Eq.~(\ref{e.FLTFQ3}) becomes
\be\label{e.dqgen}
\frac{\dd U}{\dd\kappa\rho}= \frac{\kappa Q}{\sqrt{3}(1+w)\kappa\rho\sqrt{\kappa\rho + U}-\kappa Q }\,.
\ee
While this may be difficult to integrate in general, one can rewrite the Friedman equation~(\ref{e.FLTFQ1})  as
$\frac{\dd 3H^2}{\dd\kappa \rho} = 1+\frac{\dd U}{\dd\kappa \rho}$
to get
\beq\label{e.H2ofrho}
\frac{\dd 3H^2}{\dd\kappa \rho} &=&  \frac{\sqrt{3H^2}}{\sqrt{3H^2}-\frac{ Q}{\sqrt{3}(1+w)\rho}}\,.
\eeq
Then, the conservation equation~(\ref{e.FLTFQ2}) takes the form
\be\label{e.Qrhodea}
\frac{\dd\ln\rho}dd\ln a^{-3(1+w)} = 1-\frac{Q(\rho)}{\sqrt{3}(1+w)\rho\sqrt{3H^2}} \,.
\ee
Hence, given $Q(\rho)$,  Eq.~(\ref{e.H2ofrho}) provides $H(\rho)$ and then Eq.~(\ref{e.Qrhodea}) gives  $a(\rho)$.

\subsubsection{Choice of $Q(\rho)$}

So far the source term has been kept completely free. 

First, let us stress that if one modifies the continuity equation for the particle number current $n^\mu =n u^\mu$ as $\nabla_\mu n^\mu = \Gamma$ and if we consider a fluid of massive particles for which the stress-energy tensor is $T^{\mu\nu}= \rho u^\mu u^\nu = M n u^\mu u^\nu$, it follows that $u_\nu \nabla_\mu T^{\mu\nu} =- M\Gamma$.

To go further, we shall consider the Boltzmann equation 
\be
L[f] = p^\alpha\partial_\alpha - \Gamma_{\nu\rho}^\mu p^\nu p^\rho \partial_{p^\mu} = C[f]
\ee
with $L$ the Liouville term and $C$ the collision term, and include matter creation along the lines presented in Refs~\cite{Uzan:1998mc,Triginer:1996pe}. The first two moments of the  distribution function $f(x^\alpha, p_\beta)$ define the particle current and stress-energy tensor as
\beq 
n^\mu(x^\alpha) &=& \int p^\mu f(x^\alpha, p_\beta) \pi_+(p_\beta), \\
T^{\mu\nu}(x^\alpha) &=& \int p^\mu p^\nu f(x^\alpha, p_\beta) \pi_+(p_\beta)\,
\eeq
with $\pi_+$ the volume element of the tangent space. It follows that the two first moment of the Boltzmann equation gives the two conservation equations
\be
\nabla_\mu n^\mu = \epsilon,\quad\hbox{and}\quad
\nabla_\mu T^{\mu\nu}=Q^\nu
\ee
with the source terms
\be
\epsilon = \int C[f] \equiv n\Gamma,\quad
Q^\mu \int p^\mu C[f]\,.
\ee
If one expands the interaction term as $C[f] =\left( -\Gamma_1 u^\mu p_\mu + \Gamma_2 \right) f$ then $\epsilon = -\Gamma_1 u^\mu n_\mu + \Gamma_2 n$ and $Q^\mu = -\Gamma_1 u^\nu T^\mu_\nu + \Gamma_2 n^\mu$ so that
\be
\epsilon =(\Gamma_1+\Gamma_2)n 
\qquad\hbox{and}\qquad
Q= \Gamma_1\rho + \Gamma_2n\,.
\ee
Any particle creation is associated with a source term and a force in the conservation of the stress-energy tensor. At the simplest ansatz, we can retain
\be\label{e.defQ0} 
Q[\rho] = \Gamma \rho\,
\ee
to investigate the cosmological effect of such particle creation.

Indeed, to go further one needs to identify a physical process that would lead with this matter creation and we shall discuss that crucial issue later. Still, many studies have investigated phenomenparticle creation by focusing on the entropy production~\cite{Peter:2013avv}. From te definition of entropy 
\be
T\dd s = \dd\frac{\rho}{n} + P\dd\frac{1}{n} 
=\frac{1}{n}\left[ \dd\rho -(\rho+P) \frac{\dd n}{n}  \right]
\ee
and assuming $\dot n + \theta n = \Gamma n$, one gets that $T\dot s = u^\mu Q_\mu-(\rho+P)\Gamma$ so that under the assumption of an isentropic evolution, {\em i.e.} $\dot s=0$, 
\be
 u^\mu Q_\mu = (\rho+P)\Gamma\,.
\ee
It has became usual~\cite{Triginer:1996pe,Zimdahl:1999tn} to define $\pi\equiv-{u^\mu Q_\mu }/{\theta} = -{(\rho+P)}\Gamma/{\theta}$ enters the energy conservation equation  as a bulk viscous pressure
\be
\dot \rho + \theta(\rho+P+\pi)= 0,.
\ee
$\Gamma>0$ implying $\pi<0$ so that particle creation is associated to a negative pressure and hence could contribute to the late time acceleration of the universe. This led~\cite{Cruz:2024inn,Cardenas:2026dtv} to assume $\pi$ independent from the matter creation, the  entropy will be sourced as $n T\dot s= -\theta\pi -(\rho+P)\Gamma-\dot U$ opening a large class of possible models. Indeed, as already emphasized,  the effect of the matter creation is to modify the density evolution so that it can formally be mapped to a modification of the equation of state.

We shall not make this hypothesis that is used in a large fraction of the literature for several reasons, the first being that is has been extensively studied. Then, it is not necessary when we attack the problem through reconstruction, as we shall do later and, to finish, we want to draw the generic conclusions both at the background and perturbation level of the simplest form~(\ref{e.defQ0}) with $\Gamma$ a constant, arising from microphysics and that shall not depend on $H$. Nevertheless, as we have seen, once the integrability condition is used, this extra-term acts at the perturbation level as a non-adiabatic pressure.

\subsubsection{Cosmological dynamics}

\begin{figure}[hptb]
  \centerline{\includegraphics[scale=.9]{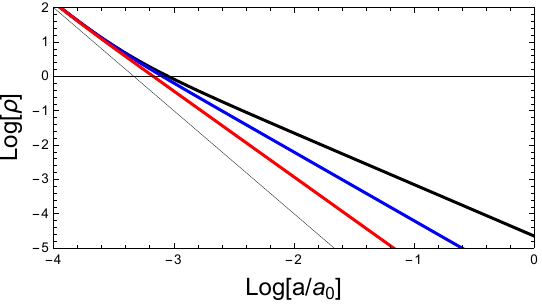}}
  \caption{Reconstruction of $\rho(a)$ from Eq.~(\ref{e.racon}) assuming $w=0$. The thin line represents the standard evolution $\rho\propto a^{-3}$ while the black, blue, red lines correspond respectively to $Z_0(\gamma,\rho_\infty)=1,,2,5$. One can check that when $Z_0\rightarrow\infty$, one recovers $\rho\propto a^{-3}$ and that for $Z_0=1$ we have a transition from $a^{-3}$ to $a^{-3/2}$ as expected from Eq.~(\ref{e.solQ1}).}
  \label{fig:7}
\end{figure}

With the choice~(\ref{e.defQ0}), the cosmological equation~(\ref{e.H2ofrho}) simplify to
\be\label{e.3HG}
\frac{\dd 3H^2}{\dd\kappa\rho} = \frac{\gamma\sqrt{3H^2}}{\gamma\sqrt{3H^2}-1}
\quad{\rm with}\quad
\gamma \equiv \frac{\sqrt{3}}{\Gamma}(1+w)\,.
\ee
which integrates as
\be\label{e.friedG1}
3H^2-\frac{2}{\gamma}\sqrt{3H^2}=\kappa(\rho + \rho_\infty)
\ee
with $\rho_\infty$ an integration constant.  It can be noticed that  this form is similar to the Friedman equation that appears in brane cosmology in the particular case of the DGP model~\cite{Dvali:2000rv} when considered~\cite{Deffayet:2000uy} for a Friedman-Lema\^{\i}tre brane in a Minkowski bulk. It follows that 
\beq\label{e.friedG2}
3H^2= \kappa(\rho +\rho_\infty)+ \frac{2}{\gamma^2}\left[1 + \varepsilon  Z(\rho)\right] 
   =\frac{\left[1 + \varepsilon Z(\rho)\right]^2}{\gamma^2} ,
\eeq
with $Z\equiv \sqrt{1+ \gamma^2\kappa(\rho +\rho_\infty)} $ and  $\varepsilon={\rm sgn}(\gamma\sqrt{3H^2}-1)$. While we have two branches for $\varepsilon=\pm1$, it is clear from the second expression that $H^2$ always remains positive. The conservation equation~(\ref{e.Qrhodea}) then leads to
\be
\dd\ln \rho  = 3(1+w)\left( \frac{1}{\gamma\sqrt{3H^2}}-1 \right)\dd\ln a
\ee
that can be integrated, once Eq.~(\ref{e.friedG2}) is used, as
\be\label{e.racon}
(Z^2-Z_0^2)\left\vert \frac{Z-Z_0}{Z+Z_0} \right\vert^{\varepsilon/Z_0} =  \lambda\gamma^2 a^{-3(1+w)}
\ee
with $Z_0=Z(0)$ and making use of $\gamma^2\rho = Z^2-Z_0^2$. In general this cannot be inverted but in the particular case when $\rho_\infty=0$. Then, for $w=0$ in the branch $\varepsilon=+1$, {\em i.e.}, $Z_0=1$, we conclude that
\beq
\kappa\rho &=& \kappa\rho_{m0} a^{-3}+ \frac{2\sqrt{\kappa\rho_{m0}}}{\gamma}a^{-3/2}\,, \label{e.solQ1}\\
3H^2 &=& \left[\sqrt{\kappa\rho_{m0}} a^{-3/2} + \frac{2}{\gamma}\right]^2\,, \label{e.solQ2}
\eeq
after setting the integration constant $\lambda=\rho_{m0}$. When $\Gamma\rightarrow0$, $\gamma\rightarrow+\infty$ and we recover a standard matter-dominated cosmology. It is tempting to define $\Omega_{m0}=\kappa\rho_{m0}/3H_0^2$ and $\Omega_{\Lambda0}=(2/\gamma)^2/3H_0^2$ so that this solution interpolates between a matter-dominated era and a cosmological constant dominated era with an extra-component with effective equation of state $w=-1/2$ so that it can be considered as a dark-energy component the amount of which is fixed to $\Omega_{\times 0}=2\sqrt{\Omega_{m0}\Omega_{\Lambda0}}$. It is also clear that the matter creation determines the transition to the accelerated cosmic expansion so that it can be interpreted as the transition to a {\em Steady State phase} that is a late time attractor. Note that when the constant $\rho_\infty\rightarrow+\infty$, $Z_0\rightarrow+\infty$ and one recovers $\kappa\rho\propto a^{-3(1+w)}$. The dependence of the reconstructed $\rho(a)$ is illustrated on Fig.~\ref{fig:7}

\subsection{Reconstruction}

As is now common in cosmology, we address the reconstruction problem, {\em i.e.}, can we obtain the source term $Q(\rho)$ that reproduces a given $H(a)$. Even if this source term may not be physically realistic, such constructions highlight that the same cosmological histories may be interpreted in very different ways, hence raising the question of the degeneracy of the model-building.

\subsubsection{Generic scheme}

To that goal, we first  rewrite the conservation equation~(\ref{e.FLTFQ2})  as $(\kappa\dot\rho + \dot U)-\dot U +3H(1+w)(\kappa\rho + U) -3H(1+w)U=\kappa Q\,.$ The first term gives $\kappa\dot\rho + \dot U= 3(H^2)^. $ thanks to Eq.~ (\ref{e.FLTFQ1})  and the third $3H(1+w)(\kappa\rho + U)=9H^3(1+w)$.  To finish Eq.~ (\ref{e.FLTFQ3}) allows one to express $\kappa Q$ in terms of $\dot U$ so that using $\dd X/\dd t = Ha \dd X/\dd a$ leads to
\be\label{e.intU}
U(a) = \frac{1}{1+w} a\frac{\dd H^2}{\dd a} + 3H^2 \,.
\ee
Then, from Eq.~ (\ref{e.FLTFQ3}),
\be\label{e.getQ}
\kappa Q(a) = -Ha\frac{\dd U}{\dd a}\,,
\ee
and, to finish, the matter density is obtained directly from~ (\ref{e.FLTFQ1})  as
\be\label{e.getrho}
\kappa\rho(a) = 3H^2-U = -\frac{1}{1+w} a\frac{\dd H^2}{\dd a} \,,
\ee
providing an exact parametric reconstruction of $Q(\rho)$. 

\subsubsection{Revisiting dark energy}

We consider the dark-energy model in which $w=0$ for the (baryonic+ dark) matter and $w_{\rm de}(a)$ for dark energy so that the background dynamics derived from
\be
H^2 = H_0^2\left[ \Omega_{m0} a^{-3} + \Omega_{{\rm de}0}\hbox{e}^{-3\int_0^{\ln\frac{a}{a_0}}(1+w_{\rm de})\dd\ln a}\right]\,.
\ee

\begin{figure}[hptb]
  \centerline{\includegraphics[scale=.8]{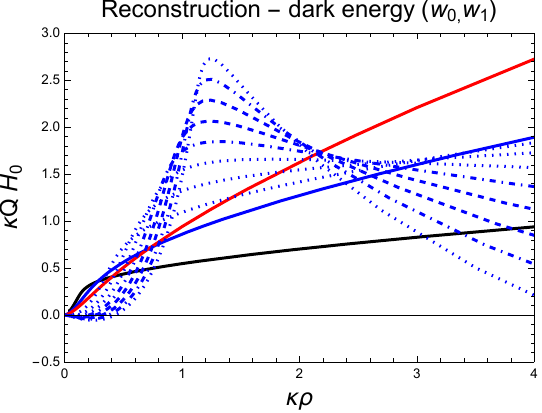}}
  \caption{As an example, one can reconstruct  dark energy models with an equation of state parameterized by Eq.~(\ref{e.CPLeq}) assuming $w_0=-0.7$ (black) $w_0=-0.9$ (red) or $w_0=-0.8$ (blue). While all solid lines assume $w_1=0$, the dashed and dotted lines allows $w_1$ to vary from $-0.1$ to $-0.8$ to get values in the range of the claim by DESI~\cite{Abreu:2025zng,DESI:2025zgx}.}
  \label{fig:3}
\end{figure}

The CPL parameterisation used in many data analysis takes the form $w_{\rm de}=w_0+w_1(1-a)$ so that
\be\label{e.CPLeq}
\hbox{e}^{-3\int_0^{\ln\frac{a}{a_0}}(1+w_{\rm de})}= a^{-3(1+w_0+w_1)}
\hbox{e}^{-3w_1(1-a)} \,.
\ee
The example of reconstruction are depicted on Fig.~\ref{fig:3}, allowing to explore the range of values compatible with the recent DESI results~\cite{DESI:2025zgx,Abreu:2025zng}. When $w_0+w_1$ becomes smaller than $-1$, $Q(\rho)$ becomes non-monotonic.

\begin{widetext}
\subsubsection{1-parameter models}

Inspired by the solution~(\ref{e.solQ1}-\ref{e.solQ2}), consider the family of models at small redshift
\be\label{e.HmodelK}
H^2 = H_0^2\left\lbrace \left[ \alpha_n  a^{-3/n} + \beta_n \right]^n + K    \right\rbrace
\ee
with  the constraint $(\alpha_n + \beta_n)^n  +K = 1$. These two free parameters can be identified as
\be
\alpha^n_n = \Omega_{m0} \, \qquad
\beta^n_n+ K = \Omega_{\Lambda0} 
\ee
to which we add
\be
\Omega_{\times0}(\alpha,\beta) = 1-\Omega_{m0} -\Omega_{\Lambda0} 
\ee
so that the Hubble equation  contains as the fastest and slowest redshifting components what we would call dust and a cosmological constant in the standard description. For any $n$, this family of models interpolate with a pure $\Lambda$CDM when $\beta=0$ to a pure Q-TF when $K=0$, hence offering a large span of behavior component $\Omega_{\rm\times0}$ that would usually be interpreted as a late time dark-energy component; see Fig.~\ref{fig:2}.

The reconstructed model is, keeping in mind we assumed $w=0$,
\beq
\frac{U}{H_0^2} &=& 3 \beta_n  \left[ \alpha_n  a^{-3/n} + \beta_n  \right]^{n-1} +3K\,,   \\
 \frac{\kappa Q }{H_0^3} &=& \frac{9(n-1)}{n}  \beta_n  \alpha_n a^{-3/n} 
    \left[ \alpha_n a^{-3/n} + \beta_n\right]^{n-2}\sqrt{ \left[ \alpha_n a^{-3/n} + \beta_n\right]^n + K }  \\
\frac{\kappa \rho}{H_0^2} &=& 3 \alpha_n a^{-3/n}  \left[ \alpha_n a^{-3/n} + \beta_n 
\right]^{n-1}  \label{e.rhodea} \,.
\eeq

\begin{figure}[hptb]
  \centerline{\includegraphics[scale=.64]{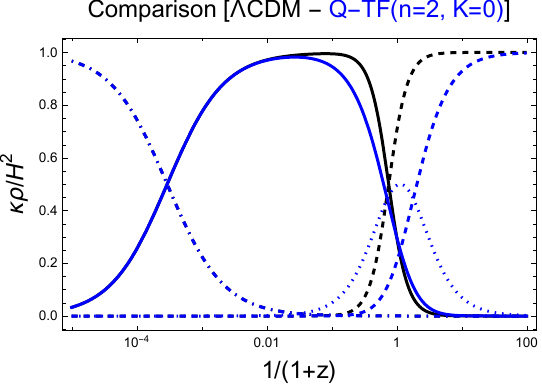} \includegraphics[scale=.64]{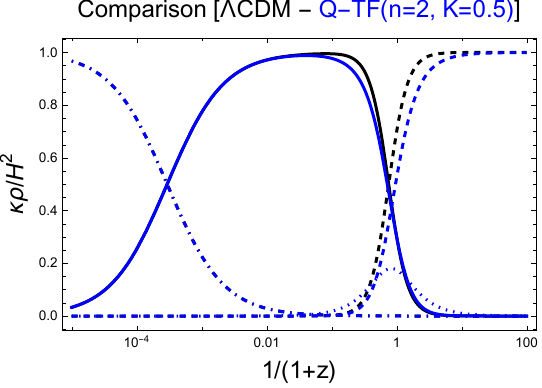} \includegraphics[scale=.64]{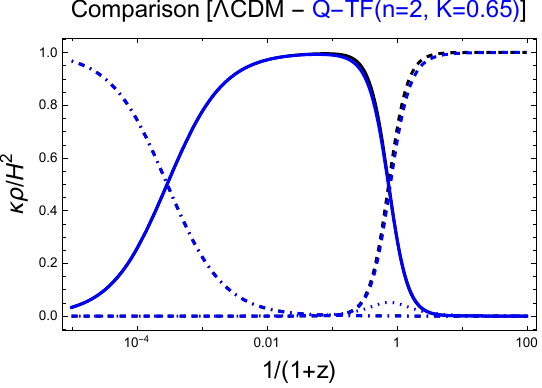}}
  \caption{[Top] Comparison of the $\Lambda$CDM [black lines] and the Q-TFE model [blue lines] for $n=2$ assuming $\Omega_{m0}=\alpha_2^2=0.3$ and  $K=0,.05,.065$. }
  \label{fig:2}
\end{figure}
\end{widetext}

\begin{figure}[hptb]
   \centerline{\includegraphics[scale=.95]{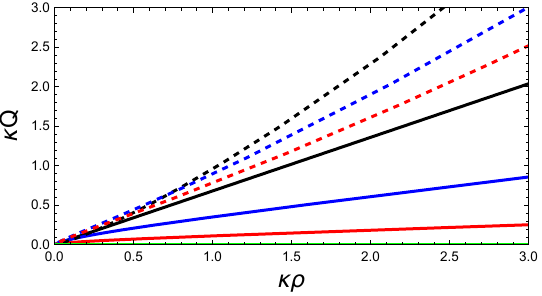}}
  \caption{Reconstruction of the source term $Q(\rho)$ for the model~(\ref{e.HmodelK}) assuming $n=2$ (Solid) or $n=5$ (Dahed) for $\alpha_2^2=0.3$ and  $K=0, 0.05, 0.065$ respectively (Black, Blue, Red). The limit $K=0.7$ (Green) recovers by construction the $\Lambda$CDM model, {\em i.e.}, $Q(\rho)=0$.}
  \label{fig:2b}
\end{figure}

In general we end up with a parametric expression for $Q(\rho)$ but in the particular can of $n=2$ for which Eq.~(\ref{e.rhodea}) can be inverted to get, keeping the positive solution,
\be
\alpha_2 a^{-3/2} = \frac{1}{2} \beta_2  \left[-1+ \sqrt{1 + \frac{4  \kappa\rho}{3\beta_2^2H_0^2} } \right]
\ee
so that
\be
Q(\rho) = \Gamma\rho  \left[1 +  K  \frac{\sqrt{1+ X }-1}{X^2}\right]^{1/2} \quad
\Gamma \equiv\frac{3}{2}  \beta_2 H_0 
\ee
with $X= 4\kappa\rho/  3\beta_2^2H_0^2$. Clearly, in the particular case $K=0$, $Q(\rho) = \frac{3}{2} \beta_2  H_0 \rho$ and the particle creation rate is of order $\Gamma/H_0\sim\frac{3}{2}\sqrt{\Omega_{\Lambda0}}$ so that structurally the amplitude rate of $\Gamma$ is completely determined by the background dynamics; which is no more the case when $K\not=0$ since it can be adjusted to have $\Gamma$ as small as wanted. Some reconstructed source terms are presented in Fig.~\ref{fig:2b}.

To finish, the Friedman equation takes the form
\be
H^2 = \frac{\kappa}{3}\rho + \frac{1}{2}\beta_2^2H_0^2\sqrt{1+X} + \left(K +\frac{\beta^2}{2}\right) H_0^2\,.
\ee
In the limit in which $\beta_2^2\ll \alpha_2^2,K$, so that the expansion history departs from the $\Lambda$CDM by a term or order $\beta_2/\alpha_2\sim(\Gamma/H_0)/\Omega_{m0}$, we get 
$$
Q(\rho) = \Gamma\rho  \left[1 +  K \left(\frac{\Gamma^2}{3\kappa \rho}\right)^{3/2} \right]^{1/2} \,.
$$

\subsection{Effect on the growth of the matter contrast}

While the complete analysis of the perturbation equations is beyond the scope of this article, we can describe the effect of the source term on the evolution of the density contrast that derives from the system~(\ref{e.pertfin1}-\ref{e.pertfin5}). Note that insight within Newtonian perturbations and a different choice of source term has been presented in Refs.~\cite{Nayeri:1999bk,Jesus:2011ek,Nunes:2016tsf}.

To that goal, we define the density contrast $\delta\equiv\Delta/\rho$ and $\delta_f\equiv f/\rho$. Assuming a dust universe ($w=c_s^2=0$) the functions associated with the source term reduce to $\Xi=a Q/\rho$ and $\Upsilon=Q_{,\rho}$. The Laplacian of the Euler equation~(\ref{e.pertfin3})  and the use of the Poisson equation~(\ref{e.pertfin2}) gives
\be
\Delta v'+ {\cal H}\Delta v+\frac{\kappa \rho a^2}{2}(\delta+\delta_f)=\Delta\delta_f
\ee
while the constraint equation~(\ref{e.pertfin5})  gives
\be
\delta_f' -(3{\cal H}-2\Xi)\delta_f=-aQ_{,\rho} \delta\,.
\ee
Then, the continuity equation~(\ref{e.pertfin4}) gives
\be
\delta'=(a\Upsilon-\Xi)\delta-(3{\cal H}-\Xi)\delta_f-\Delta v\,.
\ee
Setting $\Omega\equiv a\Upsilon-\Xi$, and considering the sub-Hubble limit in which $k/{\cal H}\gg 1$, we obtain the general equation for the growth of structure
\be
\delta''+({\cal H}-\Omega)\delta'-\left[\frac{1}{2}\kappa \rho a^2+\Omega'+{\cal H}\Omega\right]\delta =\Delta\delta_f\,.
\ee
This shows that the source term $\Delta\delta_f$ will have a scale-dependent effect on the growth rate on super-Hubble scale.

In order to get an order of magnitude of this effect, let us consider the simplest case $Q=\Gamma\rho$, $\Omega=0$ so that we get the closed system
\beq
&& \delta''+{\cal H}\delta'- \frac{1}{2}\kappa \rho a^2 \delta =\Delta\delta_f\,, \\
&& \delta_f' -(3{\cal H}-2a\Gamma)\delta_f= -a\Gamma \delta\,.
\eeq
As usual, it is easier discussed when using the scale factor as time variable. Once we set $H=H_0 E(a)$ and $\Gamma_0\equiv \Gamma/H_0$, we obtain
\beq
&& a\frac{\dd \delta_f}{\dd a} +\left[\frac{2\Gamma_0}{E}-3\right]\delta_f = -\frac{\Gamma_0 }{E}\delta \label{e.df1}\\
&& \frac{\dd^2\delta}{\dd a^2}+\left(\frac{3}{a}+\frac{\dd\ln E}{\dd a}\right) \frac{\dd\delta}{\dd a}
 -\frac{3}{2} \Omega_{m0} \left(\frac{\rho}{\rho_{m0}}\right) \frac{\delta}{a^2E^2}  \nonumber\\
&&\qquad \qquad \qquad \qquad =\left(\frac{k}{H_0}\right)^2 \frac{\delta_f}{a^4E^2}\label{e.df2}
\eeq
with the standard definition $\Omega_{m0}= \kappa\rho_0/3H_0^2$. The l.h.s. of the equation of evolution of the growth rate is the standard one~\cite{Peter:2013avv} but now the source terms acts through the forcing of the r.h.s. that can dominate on sub-Hubble scale. Hence, there is a competition between the standard gravity term arising from the Poisson equation and the source term proportional to $k^2$. It is a textbook result~\cite{Peter:2013avv} that the solutions of the homogeneous equation~(\ref{e.df2}) are the decaying mode $\delta_-\propto E(a)$ and the growing mode $\delta_+\propto a$. This implies that the general solution of Eq.~(\ref{e.df1}) is
\beq\label{e.90sol}
\delta_f &=& a^3\hbox{e}^{\frac{4}{3}\Gamma_0 a^{3/2}} \left[ \lambda - \right. \\ 
&&\left. \frac{2}{3}\left(\frac{4}{3}\right)^{2/3} \Gamma_0^{4/3} \Gamma\left( -\frac{1}{3};-\frac{4}{3}\Gamma_0 a^{3/2} \right)  \right]  \nonumber
\eeq
with $\lambda$ a constant of integration. Since $a\in[0,1]$, it follows that for $\Gamma_0\ll 1$,
\be\label{e.90}
\delta_f \sim 2 \Gamma_0 a^{5/3} \sim 2\Gamma_0 \frac{\delta}{E(a)}
\ee
so that the ratio between the $\Gamma$ and the gravity  forcings is
\be
\frac{\left(\frac{k}{H_0}\right)^2 \frac{\delta_f}{a^4E^2}}{\frac{3}{2} \Omega_{m0} \left(\frac{\rho}{\rho_{m0}}\right) \frac{\delta}{a^2H^2} } \sim \frac{4}{3}\left(\frac{k}{H_0}\right)^2\Gamma_0a^{5/2}.
\ee
As a conclusion, the effect of $\delta_f$ increases with time and if we want the particle creation not to affect the power spectrum at the comoving scale $k$, we typically need to satisfy
\be
\frac{\Gamma}{H_0}\ll\frac{3}{4}\left(\frac{H_0}{k}\right)^2\,.
\ee
As an order of magnitude, take the typical $k\sim 0.1 h {\rm Mpc}^{-1}$ scale, hence $k/H_0\sim300$, so that the constraint would impose $\Gamma/H_0 \lesssim {\cal O}(10^{-5}-10^{-6})$. The fact that the growth of structure is so sensitive to a tiny force comes from the facts that (1) $f$ acts through a gradient exactly as a pressure term hence the factor $(k/H_0)^2$ which is of order $10^5$ for  $k\sim 0.1 h {\rm Mpc}^{-1}$. this is similar as the Jeans argument that pressure, even small beats gravity on small scales and indeed, one only needs $\delta_f\sim10^{-5}\delta$ for it to equal gravity on this scale. Then, (2) $f$ is sourced by $\Gamma\rho\delta$ and remains almost constant so that $\delta_f$ scales as $a^{-3}$ for its homogeneous mode and $a^{-5/2}$ for the particular solution. Since it redshifts slower than $\rho_m$ its effects increase with time. Let us also emphasize the high sensitivity of the effect on the initial conditions.  While we have set the homogeneous mode to 0 in our numerics, choosing $f(a_i)=0$ at the onset of the matter era ($a_i\sim 10^{-3}$) then the homogeneous part will dominate by a factor $(a/a_i)^{1/2}\sim 30$ today; see Eq.~(\ref{e.90sol}) and the two contributions have different signs. This leads to two conclusions.
\begin{enumerate}
\item The simplest $Q=\Gamma\rho$ model requires $\Gamma/H_0\sim{\cal O}(1)$ to explain the cosmic acceleration which, given our order of magnitude, would let strong imprints on the matter power spectrum. Hence a consistent analysis of the perturbations, taking into account with the integrability condition, constrain its validity.
\item But, if one consider a model with $\Gamma_0\ll 1$ then the background equations are similar as the $\Lambda$CDM model and the matter creation will affect the matter power spectrum. $\delta_f$ will suppress $\delta$ if $\Gamma>0$ then leading to oscillations as for any pressure forcing {\em if} the initial conditions are such that $\delta_f(a_{\rm init}=0)$ so that the particular solution is dominating. On the other hand, if initially $\delta_f$ is not vanishing, the homogeneous solution scaling has $a^3$ will dominate, hence changing the sign of the forcing. This means that a particle creation source undetectable at the background level and with a typical magnitude of 1 proton per cubic meter and per million year could be detected on the matter power spectrum.  Reversely, it can eventually solve the $S_8$ tension, {\em i.e.}, the fact~\cite{Pantos:2026koc}  that CMB points toward $S_8\sim\sigma_8(\Omega_{m0}/0.3)^{0.5} \sim 0.832-.836$ while lensing toward $S_8\sim 0.75-0.78$ so that a suppression of about 10\% could resolve the tension.
\end{enumerate}

\begin{widetext}
${}_{}$
\begin{figure}[hptb]
  \centerline{\includegraphics[scale=.64]{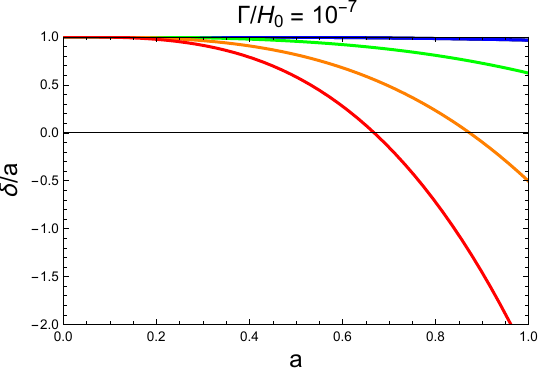} \includegraphics[scale=.64]{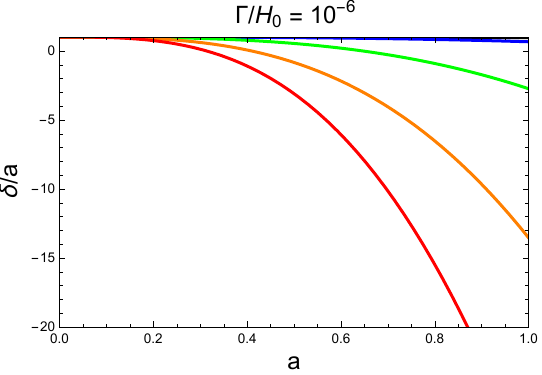} \includegraphics[scale=.64]{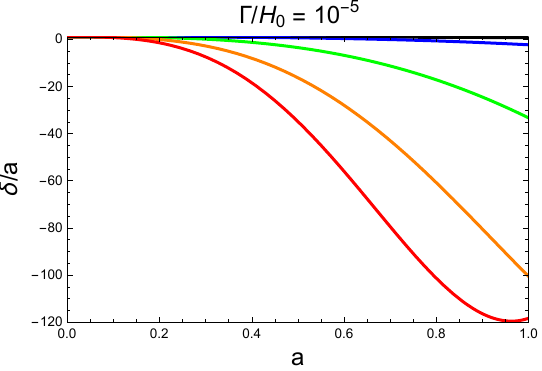}}
  \caption{Evolution of $\delta(k,a;\Gamma_0)/\delta(k,a;0)$ for $\Gamma_0=10^{-7}, 10^{-6}, 10^{-5}$ from left to right for $k/H_0=100, 300, 10^3, 2\times 10^3, 3\times 10^3$ (resp. in Black, Blue, Green, Orange and Red), {\em i.e.}, for scales ranging from $0.03$ to $1\,h^{-1}$~Mpc$^{-1}$. It illustrates that for mall $\Gamma_0$ the forcing term suppresses the density contrasts, that eventually become negative and grow and even oscillates for large $\Gamma_0$. This simple integration relying on the sub-Hubble equations~(\ref{e.df1}-\ref{e.df2}) demonstrates that $\Gamma_0$ is severely constrained from the matter power spectrum but that a value smaller smaller than some $10^{-7}$ may allow us to solve the $S_8$ tension. Note also that given our estimate~(\ref{e.90}) we observe a degeneracy $(k/H_0)^2\Gamma_0$.}
  \label{fig:8}
\end{figure}
\end{widetext}

Indeed, a full analysis including super-Hubble modes needed in particular to compute the CMB anisotropies would be required. But our present goal is to emphasize the importance of the integrability condition at the perturbation levels and the fact that (1) it constrains strongly source terms that are allowed at the background level and (2) may offer a viable solution to the $S_8$ tension.

\section{Discussion}\label{sec4}

This article investigated the possible degeneracy of the standard $\Lambda$CDM and a model with particle creation. While it does not aim at claiming that this interpretation is as good as the standard $\Lambda$CDM, it hopes to raise questions on our ability to demonstrate the existence and catch the true nature of the new physics behind dark energy from cosmological data.

To that goal, and in order to have a consistent description of matter creation, we have shifted from General Relativity to trace-free gravity, a.k.a modular gravity. This theory has numerous benefits, apart from the fact that it is well-defined and allows one to solve the question of the gravitating vacuum energy, it is indistinguishable from General Relativity at the classical level in vacuum. After describing the cosmological background dynamics and the perturbation theory, we have concluded that while the integrability condition at the background level let the choice of the source term $Q(\rho)$ free, it sets strong constraints on its form at the perturbation level. In particular we have shown that apart from some very specify source terms scaling as $\rho^{c_s^2/(1+w)}$, the energy transfer associated to the particle creation is always accompanied by a force. We have emphasized that even in the case with $Q=0$ in which the background equations are identical as the $\Lambda$CDM, the perturbation equations are compatible with a  ``space-dependent cosmological constant'' that can be interpreted to a non-adiabatic pressure. This can open a new phenomenology but more important raises important questions: this model is set by the initial conditions and does not evolve but affects the growth of density perturbations. One can envisage that such a mode can be tuned to explain tensions such as the $S_8$ tension hence giving an example where the discrepancy will be related to initial conditions rather than new physics. Indeed, at that level of analysis, it is only a speculation, but that opens to an interesting phenomenology.

Then, we have (1) given a general way of solving the cosmological dynamics with an example to the $Q=\Gamma\rho$ case and (2) described the reconstruction problem. The first point allows us to interpret the late time acceleration of our universe has a Steady state phase, hence giving a different interpretation of the cosmological constant, an alternative worth considering given the recent analysis~\cite{Perez:2020cwa,Schiavone:2026agq}. The second point shows that this class of physical models is at the background level at least as good from an empirical point of view as any other phenomenological dark energy model, and actually maybe better if we take into account that it suppresses the cosmological constant problem. It raises the question of whether, even with infinite precision, the cosmography alone can reveal the true nature of physics beyond the acceleration of universe. Since both formulations are strictly identical when $Q=0$ and $w_{\rm de}=-1$, turning on $Q$ can be considered as a new phenomenological deformation of the $\Lambda$CDM to investigate the physics behind the acceleration with possible connections with thermodynamics~\cite{Jacobson:1995ab}.

As the vacuum energy problem remains unsolved by all dark energy models, we have to face the origin of the matter creation, which remains the main physical limitation of this discussion event though, as we estimated, the effect is tiny -- remind: 1 proton/m$^2$/yr$^{-1}$ -- and so far not constrained experimentally, contrary to the cosmological constant problem which has dramatic effects on our universe unless an unexplained fine-tuning is assumed.  Several ways can be enisaged. Quantum particle creation in curved spacetime~\cite{Ford:2021syk} is the most natural and non-speculative idea that was actually considered in the case of the Steady State~\cite{SSmodelPhys,Liboff:1992,Liboff:1994vh} and is of importance in the context of dark matter~\cite{Kolb:2023ydq}. The connection with fluid viscosity was investigated in Refs.~\cite{Hu:1982twp,Markkanen:2016jhg}. It was acknowledged~\cite{Frieman:1985fr,Campos:1991ff,Cespedes:1989kh,Belfiglio:2025chv} that cosmological inhomogeneities can be responsible for the production of fermions, an idea that was recently revived by the possibility~\cite{Maleknejad:2024ybn,Maleknejad:2024hoz} that gravitational waves background may be at the origin of such a mechanism in the late universe. Still, in standard quantum field theory in curved spacetime, the stress-energy tensor is locally conserved. But, it does not mean there is a globally conserved total ``particle energy''~\cite{Yargic:2020iyz,Ellis:2015}. It was also argued~\cite{Amadei:2021aqd,Bengochea:2025ldo} that discreteness at the Planck scale can generate a source term $\nabla_\mu Q$ that could arise from the prescription~\cite{waldlect,Perez:2025tvg} $\langle T_{\mu\nu}(x)\rangle_{\rm ren}=\langle T_{\mu\nu}(x)\rangle-Q g_{\mu\nu}$  for the renormalized stress-energy tensor. This would open an observational window on a microscopic structure of spacetime, that can imprint inflationary perturbations~\cite{Amadei:2021aqd,Piccirilli:2023klw}. We refer to Ref.~\cite{Velten:2021xxw} for a general review on non-conservative theories of gravity. On a more speculative, but still theoretically consistent, aspect, let us mention the introduction of a mirror sector, as initially proposed  by Li and Yang~\cite{Lee:1956qn}
in an attempt to restore global parity symmetry. It was then widely investigated \cite{Kobzarev:1966qya,Kolb:1985bf,Foot:1991bp,Akhmedov:1992hh,Berezhiani:2005hv} and can actually lead to neutron injection in our world with a impact that can be constrained~\cite{Coc:2013eha,Coc:2014gia} if it takes place in the early universe.

Nevertheless, at the perturbation level, the existence of an integrability condition sets strong constraints on the form of the force associated to the particle production. On the simplest example of a source term $Q=\Gamma\rho$ we have argued that the matter power spectrum set constraints on $\Gamma$ that are typically a million times stronger. That let us speculate  that the large scale structure allows one to set strong contraints on any such mechanism even though we cannot reach a general conclusion from this particular example. On the other side, it also indicates that with such a small $\Gamma$ the Friedman equations are similar to the standard $\Lambda$CDM so undetectable but that it can suppress power on small scale, hence be an interesting phenomenological process to attack the $S_8$ tension. 

To finish, the possibility to reconcile  after decades {\em Big-bang} models and {\em Steady state} models to interpret the late time behavior of our universe may be an elegant solution at a time when we strive to define a genuinely new cosmological model. While it seems perfectly possible at the background level, we have seen that perturbations may sadly resist this picture and one still  has to find a model that will also be compatible with the large scale structure. More important, the analysis on the dynamics of the perturbation sets the stage for  thinking about ways to constrain matter conservation more severely than the background dynamics or what experimental physics could achieve.\\

\noindent{\bf Acknowledgements}  JPU thanks Jibril Ben Achour for discussions and useful comments.


\end{document}